\documentclass[manuscript]{acmart}
\AtBeginDocument{%
  }

\author{Ziyang Xu}
\email{ziyang.xu-1@ou.edu}
\affiliation{%
  \institution{University of Oklahoma}
  \department{School of Library and Information Studies}
  \city{Norman}
  \state{Oklahoma}
  \country{USA}
}
\setcopyright{none}
\usepackage{array}
\usepackage{booktabs}
\usepackage{tabularx}
\begin{document}

\title{Where Does AI Fit? Integrating Generative AI into Academic Work}


\renewcommand{\shortauthors}{Xu}

\begin{abstract}
Generative AI (GAI) is becoming embedded in academic work, supporting information seeking, writing, coding, and teaching. Recent studies document growing GAI use in research, but less is known about how people fit these tools into existing academic practices and decide when to rely on them. This study draws on semi-structured interviews with 17 faculty members, graduate students, academic staff, and librarians across disciplines. Participants used GAI alongside scholarly databases, search engines, reference-management tools, and other people. They checked sources and assessed task fit, although time constraints and gaps in expertise limited verification. They restricted AI involvement when it offered limited value, required substantial correction, or conflicted with their judgement, writing voice, or responsibility for the work. The findings show how participants position AI within existing information practices, assess its outputs, and set boundaries around its use. The paper concludes with design implications for academic AI tools.
\end{abstract}

\ccsdesc[500]{Human-centered computing~Empirical studies in HCI}

\keywords{generative AI, academic work, human-AI interaction, information practices, qualitative methods}


\maketitle

\section{Introduction}

Generative Artificial Intelligence (GAI) is becoming an integral part of daily academic work. This study uses academic work to refer to research, teaching, and academic support activities. A study on AI usage declarations in academic research found that GAI has been widely applied to academic writing, translation, proofreading, and literature-related tasks \cite{Xu2025}. Meanwhile, researchers remain concerned about issues regarding its accuracy, plagiarism risks, and implications for critical thinking \cite{mohammadi_is_2026}. These studies indicate that GAI is already involved in a wide range of academic activities. However, it remains unclear how individuals integrate these tools into their existing workflows and how they determine the role AI should play in specific tasks.  

GAI poses a unique interaction problem precisely because it is a general-purpose technology. Balayn et al.~\cite{balayn} point out that simply categorizing GAI usage into a single category may obscure important differences between user groups and their purposes for use. This issue is particularly pronounced in academic settings. Researchers can utilize the same conversational interface to generate search terms and subsequently retrieve literature. Historically, these activities relied on disparate tools and information sources, such as academic databases and search engines. Today, GAI facilitates these tasks within a single interface. This flexibility blurs the human-AI boundary, leaving users to determine which tasks to delegate to the system and which to retain under their own control. 

Recent studies have begun to focus on these decision-making processes. For instance, Jin et al. ~\cite{Jin2026AILiteracyContextualJudgement} found that graduate researchers' judgements regarding the appropriateness of GAI usage vary across different research stages; meanwhile, Lund et al. ~\cite{Lund2026AIInformationSeeking} demonstrate that within information-seeking practices, AI chatbots have not replaced search engines and academic library resources, but rather coexist and are utilized in tandem with them. 


Existing work shows that researchers adapt AI assistance to fit their practices \cite{monge_roffarello_investigating_2025-1} and sometimes limit its use to preserve aspects of research they value \cite{schroeder_large_2025}. These findings invite closer examination of what people permit AI to contribute within a task. Describing an activity as AI-assisted writing, for example, leaves open how much influence the system has over the resulting text. The effort required to check an output may also affect whether the assistance is worth using \cite{VisaniScozzi2026Verification}. This study examines how people set these limits in their academic work, focusing on the contributions they accept and the work they choose to retain.

We therefore ask:

\begin{itemize}
    \item RQ1: How is GAI integrated into academic tasks and used alongside other information sources and tools?
    \item RQ2: How do people evaluate and act on AI-generated material in academic work?
    \item RQ3: What factors shape decisions to limit or avoid GAI in particular academic tasks?
\end{itemize}

To address these questions, this study conducted semi-structured interviews with 17 participants from diverse disciplinary and professional backgrounds who are engaged in academic work. The participants included university faculty, graduate students, academic support staff, and librarians. The interviews focused on examining how participants utilize GAI in academic activities, how AI operates in tandem with existing information resources, how participants evaluate AI-generated content, and where they establish boundaries for AI involvement. 

This study contributes an empirical account of how people define the extent of GAI assistance within academic tasks. Participants described using generated material as a starting point while retaining decisions about what entered their work. Maintaining this arrangement could require further effort. Outputs sometimes needed substantial correction, and revisions intended to improve wording could alter the meaning participants wanted to preserve. Our analysis examines how these experiences informed participants’ judgements about the value and limits of AI assistance. It also documents constraints on the checking needed to assess generated material. Based on these findings, this study develops design implications for helping users specify the assistance they want and inspect whether subsequent changes remain consistent with their intentions.

\section{Related Work}

\subsection{Academic Information Behaviour and Information Practices}
In academic practice, information behavior involves how scholars activity search, evaluate, verify,organize, create and apply information across research and teaching activities \cite{falcianiwhite_information_2017,meho_modeling_2003,wilson_models_1999}. Classic models emphasize that scholarly information work extends to pre- and post-search activities such as verifying, network and information management \cite{ellis_modeling_1993,meho_modeling_2003}. Studies on the information bahavior of this group mainly focus on graduate students, doctoral students and faculty members \cite{catalano2013patterns, spezi2016information, tucci2011assessing}. 

Academic information behaviour is fundamentally defined by the institutional and epistemic practices in which it is embedded \cite{falcianiwhite_complexity_2016,falcianiwhite_information_2017}.  Scholarly information activities permeate the entire research lifecycle \cite{falcianiwhite_information_2017,396b2f431d714848af970b206be51487}. Researchers live in a hybrid information ecosystem, integrating formal information sources with interpesonal network \cite{george2006scholarly,hertzum2000information}. One the one hand, scholars rely on formal information systems, such as databases and search engines, to access information \cite{hertzum2000information}. On the other hand, advisers, collaborators and peers are also essential channel to acquire knowledge \cite{george2006scholarly,meho_modeling_2003}.

Academic information behavior is further shaped by disciplinary and environmental conditions \cite{catalano2013patterns,niu2012study}. Information-seeking practices vary with individual and environmental factors and have changed substantially with the expansion of electronic access to scholarly information \cite{hemminger2007information,niu2010,niu2012study}. The impact of information overload on researchers' behaviors has recently become a focal point in research. \cite{pontis} explore how scholars manage the vast amount of information available to them, emphasizing the need to improve information services to meet their specific requirements. This aligns with the findings of \cite{gardon}, who studied the information-seeking behaviors of academic chemists and revealed that the pressure to stay current in their fields significantly influences their information choices and attitudes.

\subsection{Generative AI in Academic Work}

GAI is gradually being integrated into the academic research process. Early discussions about tools like ChatGPT mainly focused on their potential to assist with specific research tasks, such as brainstorming research ideas, conducting literature reviews, analysing data, drafting papers, and developing research proposals \cite{Salvagno2023ScientificWriting}. Recent empirical studies on researchers and academic publishing professionals show that these systems are also being used in a broader range of research activities. Among these, academic writing, translation, language editing, and literature related tasks are the most common application areas \cite{mohammadi_is_2026,ANDERSEN2025102813}. GAI might also change the way researchers conduct certain academic tasks. For scholars conducting research across languages, AI assisted translation and language editing can alleviate some of the difficulties encountered when reading and writing academic English \cite{Hwang2023NonNativeResearchers,Song2023AcademicWritingEFL,Zenni2023LanguageBarriers}. Recent research also indicates that GAI is entering areas of research activity beyond just writing. For example, Schroeder et al. ~\cite{schroeder_large_2025} interviewed 20 qualitative researchers and found that the participants are exploring the use of LLMs for tasks such as designing research materials, qualitative coding, conceptualizing research, and obtaining feedback.  

However, it is important to note that the effectiveness of GAI varies across different tasks. Although GAI has shown immense potential in literature analysis and academic activities, its limitations remain obvious for tasks that require systematic retrieval, accurate citations, or comprehensive evidence synthesis \cite{Alshami2023SystematicReview}. Content produced by GAI might also contain fabricated or inaccurate information, so researchers need to verify its outputs against original materials rather than treating it as an authoritative source \cite{Hersh2024SearchStillMatters,doi:10.1148/radiol.230312}. Therefore, concerns about plagiarism, authorship attribution, and the authenticity of academic work have prompted the academic community to initiate discussions on the responsible and transparent use of AI \cite{Foltynek2023EthicalAI,Dwivedi2023ChatGPT,paltridge_ai_2026}.

\section{Method}

To understand how people integrate interactions with GAI into their academic practices, the authors conducted a series of seventeen semi-structured interviews between June and August 2025. Participant recruitment was primarily conducted through professional networks from prior work and academic conferences, as well as direct email outreach. The inclusion criteria required participants to be engaged in academic work within a higher-education or research setting, along with a history of interacting with GAI tools such as ChatGPT. 


These recruitment strategies resulted in 17 participant interviews, summarized in Table \ref{tab:participant_characteristics}. Within the academic environment, the interviewees for this study include professors, graduate students, academic consultants, and academic librarians. Recruitment sought variation in academic roles and disciplinary backgrounds.  Furthermore, regarding the disciplinary backgrounds of the interviewees, this study encompasses both traditional STEM fields and the humanities and social sciences. Finally, all of the interviewees were either employed at or enrolled in various universities across North America.  With participants’ consent, interviews were audio-recorded and transcribed for analysis. The study received approval from the IRB, and all participants provided informed consent.

\begin{table}[htbp]
    \centering
    \caption{Participant characteristics.}
    \label{tab:participant_characteristics}
    \renewcommand{\arraystretch}{1.2} 
    \begin{tabular}{lll}
        \toprule
        \textbf{Participant ID} & \textbf{Academic / professional area} & \textbf{Position} \\
        \midrule
        P1  & Software engineering                     & Senior consultant \\
        P2  & Software development                     & Associate professor \\
        P3  & Public and Nonprofit Management          & Senior assistant director \\
        P4  & Humanities                               & Associate professor \\
        P5  & Geography                                & Graduate student \\
        P6  & Financial management                     & Master's student \\
        P7  & Cultural studies                         & Graduate student \\
        P8  & Business administration                  & Graduate student \\
        P9  & Literature                               & Graduate student \\
        P10 & Telecommunications engineering           & Graduate student \\
        P11 & English                                  & Professor \\
        P12 & Online Learning       & Librarian \\
        P13 & Graduate Initiatives       & Librarian \\
        P14 & Library and information science          & Graduate student \\
        P15 & Information science                      & Professor \\
        P16 & Library and information science          & Associate professor \\
        P17 & Technology and justice studies           & Instructor \\
        \bottomrule
    \end{tabular}
\end{table}

The interview questions primarily focused on four dimensions of the GAI interaction process: (1) participants’ needs in academic work; (2) the utilization of traditional academic resources, such as Google Scholar and commercial databases, within academic practice; (3) the specific applications of GAI throughout the scholarly workflow; and (4) considerations of agency during use, including academic integrity and levels of trust. The detailed interview protocol is provided in the appendix. 

An iterative codebook thematic analysis was conducted to analyse the interview data \cite{guest2012applied}. The coding process comprised a total of three rounds. During the initial phase, two coders independently conducted open coding on five interview transcripts. These initial codes were subsequently synthesized to establish a codebook, which was then utilized to guide the analysis of the remaining interviews. During the second round, the codebook was iteratively refined as additional transcripts were analysed, with related codes combined, revised, or added where necessary. These codes were then organized into broader themes. During the third round, excerpts within each theme were reviewed across participants to examine recurring patterns, differences, and relationships. The entire coding process was executed within Excel. 





\section{Findings}
\begin{figure}[t]
    \centering
    \includegraphics[width=0.9\linewidth]{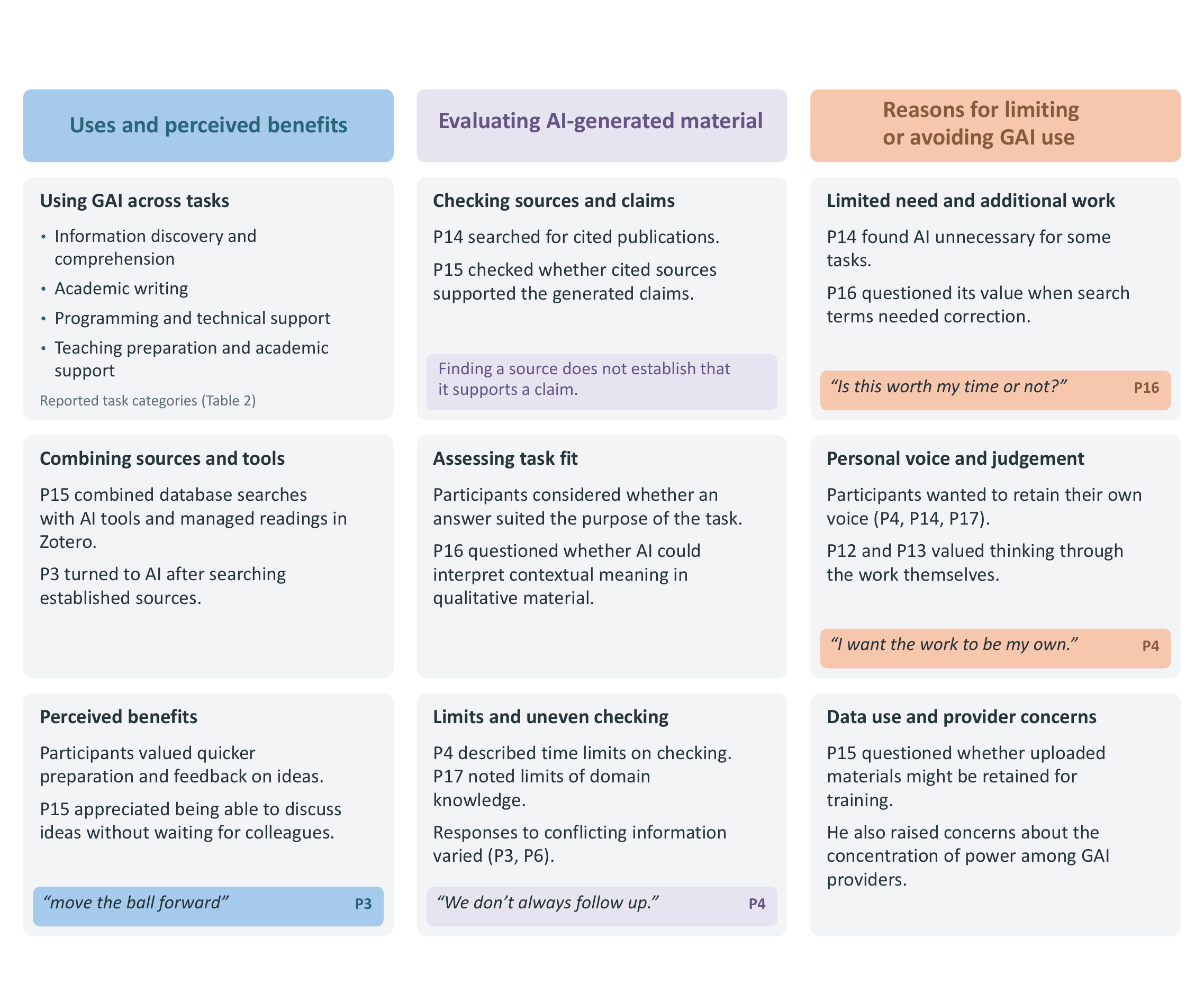}
    \caption{Overview of findings on GAI use in academic work.
    Participant identifiers accompany illustrative accounts.}
    \Description{The diagram is organized into three parallel columns, each containing three thematic boxes. The left column presents reported uses and perceived benefits of generative AI (GAI), including how participants combined GAI with other information sources and tools. The middle column describes how participants evaluated GAI outputs by checking sources and claims, assessing whether GAI was appropriate for specific tasks, and identifying limitations and inconsistencies in their verification practices. The right column presents reasons for limiting or avoiding GAI use, including limited need, the additional effort required to use and verify GAI outputs, concerns about preserving personal voice and judgment, and concerns related to data use and AI providers. Participant examples and selected quotations are included throughout the diagram to illustrate the identified themes.}
    \label{fig:findings-overview}
\end{figure}

Figure~\ref{fig:findings-overview} provides an overview of the main themes presented in this section. 

\subsection{Uses and Perceived Benefits of GAI}
\subsubsection{Using GAI Across Academic Tasks}
Table \ref{tab:ai_use_cases} summarizes the four primary applications of AI reported by the interviewees. The first category pertains to information discovery and comprehension. In this context, the interviewees primarily utilized AI as a tool for topic ideation, inquiring about which research domains are widely investigated or offer greater exploratory potential, as well as requesting AI assistance to formulate search queries. P7, P8, and P15 noted that they utilize AI to summarize and extract content from articles, as well as to identify conceptual connections across multiple publications.

The second category primarily involves assistance during the academic writing process. P4, P14, and P16 reported requesting AI to generate creative titles and refine language, thereby enhancing the readability of their prose. Furthermore, for scholars whose first language is not English, participant P7 utilizes AI for translation purposes and to summarize literature published in other languages. 

The third category encompasses programming and technical research support. For certain graduate students and professors in STEM disciplines, specifically P2 and P5, AI assists in generating custom code based on their specific requirements and updating existing software applications. Additionally, P6 noted that current AI systems can assist them in conducting data analysis and generating data visualizations.

The fourth category encompasses teaching preparation and academic support. P2 and P11 discussed utilizing AI to design assignment content and generate course syllabi. Furthermore, P11 shared that they convert presentation slides from grammar lectures into a podcast format, while P2 employs AI to draft letters of recommendation tailored to specific student characteristics.

\begin{table}[htbp]
    \centering
    \caption{Classification of AI Tool Use Cases}
    \label{tab:ai_use_cases}
    \renewcommand{\arraystretch}{1.3}
    \begin{tabularx}{\textwidth}{>{\raggedright\arraybackslash}p{5.5cm} >{\raggedright\arraybackslash}X}
        \toprule
        \textbf{Specific Use} & \textbf{Application Examples} \\
        \midrule
        
        \multicolumn{2}{@{}l}{\textit{\textbf{Information Discovery and Comprehension}}} \\ \addlinespace
        
        Topic exploration and research planning & \textbf{P14}: Generated research topics and inquired about well-researched vs. exploratory directions. \textbf{P6}: Used AI to assist with research questions, hypotheses, and method selection. \\ \addlinespace
        
        Literature discovery and query formulation & \textbf{P15}: Used Claude to generate search queries for Scopus based on research questions and background; also attempted MeSH-related searches. \textbf{P2}: Explored new research topics and obtained literature recommendations using ChatGPT. \\ \addlinespace
        
        Summarisation and synthesis & \textbf{P15}: Summarised and synthesised literature to identify potential connections. \textbf{P17}: Summarised research papers and provided materials. \textbf{P8}: Used AI to identify themes in the literature. \\ \addlinespace
        
        Concept explanation and background understanding & \textbf{P16}: Used ChatGPT to understand unfamiliar concepts and gain preliminary background. \textbf{P9}: Obtained summaries or detailed explanations as needed. \\
        \midrule
        
        \multicolumn{2}{@{}l}{\textit{\textbf{Academic Writing}}} \\ \addlinespace
        
        Title generation and outlining & \textbf{P4}: Generated a name for a reading group. \textbf{P16}: Generated presentation titles, then selected and combined words. \textbf{P14}: Obtained an outline and modified it based on personal sources and content. \\ \addlinespace
        
        Rewriting, shortening, and tone adjustment & \textbf{P3}: Adjusted harsh or unfriendly wording in emails. \textbf{P17}: Used tools to rewrite content. \textbf{P8}: Rewrote longer content to be more concise. \\ \addlinespace
        
        Translation and cross-language reading & \textbf{P7}: Translated and summarised non-English sources using AI. \\
        \midrule
        
        \multicolumn{2}{@{}l}{\textit{\textbf{Programming and Technical Support}}} \\ \addlinespace
        
        Programming and technical assistance & \textbf{P5}: Provided requirements for Google Earth Engine tasks, then asked follow-up questions about functions and parameters in the code. \textbf{P2}: Updated a legacy Ruby on Rails application using Claude Code. \\ \addlinespace
        
        Support for data analysis and visualisation & \textbf{P6}: Assisted with surveys, interview transcripts, data analysis, and visualisation. \\
        \midrule
        
        \multicolumn{2}{@{}l}{\textit{\textbf{Teaching Preparation and Academic Support}}} \\ \addlinespace
        
        Preparation of teaching and study materials & \textbf{P11}: Planned assignments and updated course syllabi. \textbf{P2}: Assisted in drafting course syllabi. \textbf{P8}: Generated questions or learning objectives based on uploaded PDFs. \\ \addlinespace
        
        Document generation and format conversion & \textbf{P11}: Converted grammar class slide decks into podcasts. \textbf{P17}: Generated PDF documents containing summarised content. \\ \addlinespace
        
        Academic communication and student-support materials & \textbf{P2}: Drafted recommendation letters based on student characteristics. \textbf{P3}: Used AI to assist with resume phrasing for job-seeking support and generated materials explaining the difference between a résumé and a CV. \\
        \bottomrule
    \end{tabularx}
\end{table}

\subsubsection{Combining GAI with Other Sources and Tools}

Findings from the interviews indicate that participants integrate AI tools with traditional information resources. P15 explained that when preparing for an academic presentation:
\begin{quote}
\itshape
``Sometimes I would do literature searches in traditional databases, I’d look in Scopus, but then I would use Elicit and some other tools, and then I would combine all of my readings in Zotero to manage the resources.''
\end{quote}

P3 mentioned that they retain the use of Google and professional association databases, and when AI systems fail to fulfill their requirements, they seek assistance from academic peers.
\begin{quote}
\itshape
``I use Google first before I use ChatGPT. I use Google first. I use our National Association database first. Like, I use those things first. And then, when I’m stuck, I go to, like, the AI and use that.''
\end{quote}
P12 and P13 explicitly described this as a problem-led process. As they explained, \textit{“you have to start with the problem [...] and what is the intention? And then from there, then you go and select the tools”} They cautioned that relying only on AI tools could narrow the range of information retrieved. 

\subsubsection{Perceived Benefits of GAI Assistance}

Participants described the benefits of incorporating AI into their scholarly practice. Time savings were particularly evident in narratives concerning preparatory work and brainstorming. P1 and P3 estimated that a brainstorming activity that previously would have taken an hour can now generate valuable ideas in approximately five minutes through the use of ChatGPT. P3 described \textit{this as helping them “move the ball forward”}.  P11 similarly emphasized the efficiency AI brings to the preparation of coursework and the revision of instructional materials, observing that \textit{"updating syllabuses doesn't have to take a million years."}

Conversations with P5 and P10 revealed that they often perceive AI as a virtual advisor. They noted that the ability to receive direct feedback through a remarkably patient communication style is a quality unmatched by human counterparts. P15 similarly noted that a significant advantage of AI is the ability to exchange ideas at any given moment, thereby circumventing the need to wait for colleagues to become available or to schedule formal meetings. 

Participants also valued recommendations that introduced alternative perspectives or novel information. P9 noted that when retrieving information on a topic with which she was already familiar, the AI highlighted certain dimensions she had not previously considered. This provided her with a fresh analytical angle for approaching the research problem.

\subsection{Evaluating and Acting on AI-Generated Material}

\subsubsection{Checking Sources and Factual Claims}
Participants indicated that during their scholarly interactions with AI systems, they rigorously scrutinize the bibliographic references cited within the content produced by the AI. P14 recounted that she asked ChatGPT to provide ten scholarly references, after which she systematically searched for each citation within her institutional databases and Google Scholar. She reported that she ultimately located only two of the provided sources. Elaborating on her verification process, she pointed out that some superficially plausible references might actually contain incongruous details, explaining that 
\begin{quote}
\itshape
"the author is a real person who has done research on that field. But they've never published that actual article."
\end{quote}
P2 similarly described that he does not trust bibliographic lists generated by AI based solely on their superficial appearance. After receiving a resource list that appears highly valuable, he verifies the items individually by clicking the provided links or searching for the associated publications through the university library. For P15, the verification process further entails determining whether a genuine connection exists between the cited literature and the summarized research findings. Synthesizing these examples demonstrates that the verification process involves not only locating the cited sources themselves but also examining the specific arguments or conclusions those documents actually support.

\subsubsection{Assessing Contextual and Task Fit}
Following the assessment of the factual accuracy of the content produced by AI, participants further evaluate whether the generated information adequately resolves their original inquiries. P11 detailed a classroom discussion regarding dystopian literature wherein students drew parallels between the narrative events and contemporary societal conditions. However, upon consulting GAI, she observed that the analytical perspective offered by the system remained strictly confined to the historical context of the book. Highlighting this limitation, she explained,\textit{ "And I had the students themselves apply those principles to modern day, and see how that tied in with the novel."}

P16 expressed similar concerns, but she focused primarily on the compromises AI makes when attempting to preserve nuanced characteristics. When discussing the analysis of qualitative research data, she questioned whether the system could accurately capture\textit{ "the sentiments, the emotions, the tone,"} particularly in contexts where meaning is heavily influenced by specific regional cultures, dialects, or linguistic backgrounds. She argued that these exact elements might represent the fundamental limitations of AI.

\subsubsection{Limits and Inconsistencies in Checking}
However, participants also acknowledged that this type of rigorous verification for content produced by AI is not always practically feasible. While discussing her research activities, P4 conceded, \textit{"We don't always follow up."} She attributed this practical limitation to time constraints, pointing out that \textit{"there are only so many hours in the day."}

Participants also offered varying descriptions regarding how they navigate conflicts between information produced by AI and empirical reality. P6 stated that he is often more inclined to favor the answers provided by the AI. His rationale is that \textit{"it's more easy to understand for most people."} Furthermore, he argued that AI might supply specific viewpoints or data that he had originally overlooked.

P3 demonstrated an alternative approach to managing such conflicts. When asked about instances where the content produced by AI contradicts her professional expertise, she stated unequivocally, \textit{"if it's gonna go against my professional knowledge, I won't trust it."} Subsequently, she mentioned that she would conduct further investigative research utilizing databases and other accessible resources. Furthermore, P17 highlighted a critical point, noting that this verification process is inherently constrained by the existing domain knowledge of the user. The participant explained that scholars cannot always rely solely on their personal expertise to judge whether the information produced by AI is accurate.

\subsection{Reasons for Limiting or Avoiding GAI Use}

\subsubsection{Limited Need and Additional Work}
For certain participants, the primary reason for avoiding AI was simply that they deemed its application unnecessary. P14 stated that the research team did not utilize the technology for qualitative coding or for drafting their research findings, explaining, \textit{"I didn't really feel like it was necessary."} While she occasionally utilized ChatGPT to assist in conceptualizing assignment topics or formulating outlines, this application did not extend across the entirety of her research activities. P11 similarly indicated that she does not expect to utilize AI extensively within her research endeavors. She explained that her current writing focuses predominantly on pedagogy and classroom practices, material that originates primarily from her personal instructional background and the collective expertise of her departmental colleagues. 

P5's use of AI tools was also task-specific. He continued to use AI for programming assistance, but after discovering errors in the references generated by the AI, he drew a different boundary around literature review work. He explained:
\begin{quote}
\itshape
“I cannot find this literature online. Where did you find it? And it said this literature is what [it] made So I make a literature review by myself. I never use AI with it, and I only use AI with the coding things.”
\end{quote}

Furthermore, a subset of participants remained skeptical regarding the assertion that AI genuinely conserves time. For P16, the decision to utilize AI also depends on the time and effort required to rectify its errors. On one occasion, while employing the system to construct retrieval strategies, P16 discovered that the search terms produced by the AI contained subject headings that did not actually exist. Consequently, she asked,\textit{ "Is this worth my time or not?"}

\subsubsection{Preserving Personal Voice and Judgement}

Participants further articulated the boundaries they established regarding the use of AI by delineating which specific tasks they believed must be executed independently. P4 and P14 explained their reluctance to allow AI to process their writing. This perspective from P4 indicates a strong sense of ownership over her scholarship, as she stated, \textit{"I want the work to be my own."} She noted that if sentences modified by others do not sound like her authentic voice, she will revise them again. Her core concern is whether the final text accurately conveys her intended meaning and whether the resulting output can legitimately be considered her personal work. P14 expressed skepticism regarding revisions that utilize AI to make a manuscript sound more professional while simultaneously erasing the personal stylistic voice of the author. She directly linked the writing process to her own sense of ownership. 

P17 articulated a similar boundary. From her perspective, summarizing content and executing grammatical corrections are acceptable practices. However, she noted that this type of textual revision can also introduce problems by altering original ideas, causing the text to sound like \textit{"some random person that is not me."} The apprehensions of the participants further extend to the fundamental processes of learning and thinking. P12 and P13 expressed concern that excessive reliance on external tools to perform cognitive tasks could diminish the capacity of an individual to independently articulate and defend their own perspectives. They argued that outsourcing the entirety of the work to AI would generate feelings of shame and a lack of engagement, ultimately leaving them with the impression that they had learned absolutely nothing.

\subsubsection{Reservations about Data Use and GAI Providers}

Uncertainty regarding the fate of uploaded materials served as another source of caution among the participants. While discussing the practice of uploading scholarly articles in PDF format, P15 raised a specific concern about whether AI tools would retain the submitted content and subsequently utilize it for future model training. When summarizing scholarly materials, P17 indicated a distinct preference for utilizing NotebookLM. Additionally, she approved of her conceptual understanding of how NotebookLM functions, noting that it centers its analysis specifically on documents supplied by the user instead of heavily incorporating external information from the internet. She explained that data derived from the broader internet could potentially \textit{"cloud my judgement."}

The apprehensions of P15 further extended to the organizations and corporations responsible for providing AI services. He expressed a growing concern regarding the excessive consolidation of power among a small number of massive technology firms, alongside the overarching commercial interests driving these entities. While explaining his historical preference for Claude, P15 recalled that he originally perceived the organizational values of Anthropic to be more closely aligned with his own ethical stance.

\section{Discussion}

\subsection{GAI as an Information Intermediary}
These findings indicate that within their academic practices, participants utilize generative AI to summarize information, translate content, provide comprehensive explanations, and generate potential research directions. This intermediary role also shifts where participants allocate their effort. AI can execute certain preliminary generative tasks, such as producing candidate titles, outlines, search queries, or potential ideas. Subsequently, participants filter these options, modifying them, evaluating their alignment with the task, or integrating them with other materials. For example, P16 selected and synthesized suitable terms from ten AI-generated titles, while P3, after utilizing AI for brainstorming, subsequently determined which ideas merited implementation. Similarly, P11 required students to evaluate whether an AI-generated outline genuinely reflected their original writing intentions. Ultimately, the role of AI as an information intermediary drives a reallocation of tasks.

\subsection{Selective GAI Use in Academic Work}

The participants' narratives complicate the binary distinction between adopting and rejecting AI. The same individual might use AI for certain tasks while restricting its role in others.  This behavioral pattern can be contextualized through the literature on  \textit{non-use} within the field of HCI. Satchell and Dourish ~\cite{satchell_beyond_2009} contend that \textit{non-use} should not be conceptualized merely as a temporary delay within the trajectory of technology adoption. This perspective shifts the focus from whether to use AI to where, to what extent, and for what purposes AI is permitted to be involved in academic work. Judgements regarding the acceptability of generative AI  vary depending on the research activity and the role AI plays in the research process \cite{ANDERSEN2025102813}. 

Participants described making different choices about GAI across their work. For instance, after encountering issues with AI fabricating references, P5 chose to complete the literature review independently; however, he continues to use AI for programming tasks. P14 believes that AI can assist in developing research topics, while also explicitly stating a desire to preserve their own writing process. P17’s account shows why this arrangement could be difficult to maintain. She accepted grammatical assistance but questioned revisions that changed her intended meaning or made the text sound unlike her. These examples suggest that participants assessed AI assistance in relation to particular activities. In other words, acknowledging the value of AI does not imply that users will accept it unconditionally. As the findings of Schroeder et al. ~\cite{schroeder_large_2025} indicate, LLM assistance is deemed valuable for certain tasks; whereas for others, AI involvement may undermine practices considered core to the research process.

\subsection{Conditions Shaping Verification}
The verification practices described in Section 4.2 rely on participants' prior knowledge, their ability to access alternative information sources, and their willingness and capacity to invest additional effort. Lee et al. ~\cite{lee_impact_2025} found that insufficient domain knowledge and time constraints impede users' ability to evaluate generated content, including scenarios where users wish to verify answers but lack the requisite knowledge to make an informed judgement. The present findings extend this discussion by showing how these constraints operate in academic activities. P17 distinguished between two types of questions: those she could verify independently, and those pertaining to unfamiliar topics. Using biology as an example, she explicitly articulated this limitation, stating that her lack of domain expertise would prompt her to proactively seek assistance. Although AI-generated explanations may render a topic more accessible and understandable, determining their accuracy still requires the very domain expertise that users are striving to acquire. Tankelevitch et al. ~\cite{tankelevitch_metacognitive_2024} distinguish confidence in one’s prompting ability, confidence in the system, and confidence in one’s ability to evaluate its outputs. Consequently, confidence in one of these areas should not be treated as evidence of competence in another.

Such verification practices often necessitate moving beyond the chat interface to seek external assistance. Participants often consult academic databases (e.g., Google Scholar), review primary sources, or consult domain experts to confirm the accuracy of the information (P12, P13, P14, P15, P17). However, a pitfall emerges here: even when the AI provides references, it still raises a further question regarding what specific claims these citations actually substantiate. In light of the interview findings, this study demonstrates that locating a paper, verifying its connection to a specific claim, and evaluating the sufficiency of its evidence remain distinct verification tasks.

When considering supporting materials, it is essential to simultaneously account for the costs associated with accessing and utilizing them. Verification is an effort-intensive process. If the validation process proves too cumbersome, even participants who valued verification acknowledged that they did not always trace information back to its original source when time was limited. Research on AI-assisted decision-making helps explain why this additional effort warrants attention. Vasconcelos et al. ~\cite{vasconcelos_explanations_2023} model engagement with AI advice as a trade-off between cognitive effort and the expected benefit of a correct decision. This framework helps interpret why users may defer verification when its perceived costs are high.

\subsection{Design Implications for Academic AI Tools}
\subsubsection{Let Users Decide How Much AI Should Do}
Participants assigned the AI different roles across various tasks. To better support these diverse needs, academic AI tools should be designed to give users clearer control mechanisms. Academic writing tools could allow users to explicitly specify whether they need grammatical assistance, content condensing, structural refinement, or idea generation, while ensuring that core arguments, technical terminology, or specific paragraphs remain unchanged. Similar control mechanisms can be applied to other academic tasks. For instance, information retrieval tools could assist users in expanding and refining search queries, but would not automatically generate or summarize literature content unless explicitly requested. 
\subsubsection{Make Verification Easier}

Participants frequently verified AI-generated information by cross-referencing it with Google Scholar, academic databases, original publications, or by consulting others. Users often still need to track down the primary sources, examine the relevant sections, and critically assess whether the underlying evidence sufficiently meets their specific task requirements.  Therefore, academic AI tools could integrate verification into the standard interaction flow, so that users do not have to frequently switch out of the current chat window to verify information.  While current mainstream AI tools provide reference links for key information, merely confirming that a specific paper exists does not substantiate the AI's assertions. The system must explicitly indicate whether a given statement originates from user-provided documents, external sources, or the model's own generated content. Additionally, the system could enable users to annotate information with labels such as "verified," "contradicted," "partially supported," or "unresolved." The "unresolved" status is particularly critical, as users may lack the requisite domain expertise to make conclusive judgements. In these instances, the system should prompt users to conduct further independent searches, consult supplemental sources, or seek guidance from human experts. 

\subsubsection{Make AI Changes Visible and Reversible}

Participants' concerns regarding AI-assisted writing are frequently tied to the implications of the system altering their original work. Consequently, AI writing assistants should be designed to render the revision process more transparent and interpretable. For instance, the interface could feature a side-by-side comparison of the original and revised texts, highlighting specific AI-generated modifications and enabling users to accept or reject changes on a granular, item-by-item basis. Furthermore, a straightforward version history feature would allow users to revert to earlier phrasing if AI-generated revisions inadvertently alter the original meaning or authorial style. This design approach effectively leverages the supportive capabilities of AI while safeguarding the user's sense of authorship and agency. 

\section{Limitations}


Although the participants in our study come from multiple backgrounds, the number of participants in each group is relatively limited. In addition, all participants belong to North American institutions. Their experiences are limited by the academic resource access environment, specific institutional systems, etc., so these situations may be different in the context of other countries or institutions. Moreover, requiring prior GAI experience excluded people who had never used these tools.

\section{Conclusion}

GAI is likely to become increasingly embedded in academic work as general-purpose systems support a wider range of scholarly activities. The findings show that this integration remains closely tied to existing information practices, participants’ ability to evaluate generated content, and the degree of control they wish to retain over their work. GAI often operates alongside scholarly databases, search engines, and other sources, while its role changes according to the demands of the task and the quality of its output. Academic AI tools should therefore make it easier for users to inspect supporting evidence, define the role of AI within a task, and review changes made to their work. Better support for these practices could help people incorporate GAI while maintaining responsibility for academic judgement and output.








\bibliographystyle{ACM-Reference-Format}
\bibliography{software}

\appendix

\section{Semi-Structured Interview Guide}
\label{app:interview-guide}

The interviews followed a semi-structured protocol organised into four
parts. The questions below served as guiding questions, with follow-up
questions asked when appropriate.

\subsection{Part 1}

\begin{enumerate}
    \item What are the main information challenges you currently face in
    academic activity? For example, do you feel overwhelmed during literature
    searches or when writing technical documents?

    \item Can you give examples of how AI tools, such as ChatGPT, help meet
    your specific information needs? 

    \item When AI tools cannot meet your information needs or directly provide
    the required information, what strategies do you adopt? 
\end{enumerate}

\subsection{Part 2}

\begin{enumerate}
    \item Can you briefly describe a specific instance in which you used both
    AI tools and traditional resources to complete a writing task?

    \item How do you evaluate and verify the credibility of AI-provided
    information when integrating AI-generated content with traditional
    academic resources, such as journal articles?

    \item How do you resolve conflicts when AI-generated information
    contradicts information from traditional resources?
\end{enumerate}

\subsection{Part 3}

\begin{enumerate}
    \item Which AI tool features do you use most frequently? For example,
    brainstorming, literature summarisation, data analysis suggestions, or
    language refinement?

    \item Have AI tools significantly reduced barriers to accessing or using
    information? Can you provide an example?

    \item what role do you think this AI plays in your academic work?

    \item Can you describe an experience in which you felt surprised or
    disappointed by an AI tool's response? Was this experience similar in
    any way to collaborating with another person?
\end{enumerate}

\subsection{Part 4}

\begin{enumerate}
    \item Can you provide examples of misleading information given by AI
    tools? How did you identify and correct it?

    \item When AI-generated content conflicts with your professional or
    disciplinary knowledge, which do you tend to trust, and why?

    \item What is your view on the potential risks that AI tools pose to
    academic integrity, such as plagiarism or information distortion?
    Are there any preventive measures you use?

    \item When using AI to assist in generating text, such as literature
    reviews or research hypotheses, how do you define the boundary between
    ``reasonable use'' and ``academic misconduct''?

\end{enumerate}

\subsection{Closing Questions}

\begin{enumerate}
    \item Do you have any useful tips or practices for using AI tools in
    academic work?

    \item Do you have any additional comments or questions?
\end{enumerate}

\end{document}